\pdfoutput=1
\documentclass[pdflatex,sn-nature]{sn-jnl}
\usepackage{graphicx}%
\usepackage{amsmath}%
\usepackage{newtxtext,newtxmath}
\usepackage{xcolor}%
\usepackage{textcomp}%
\usepackage{booktabs}%
\usepackage{url}%
\unnumbered
\usepackage{placeins}
\usepackage{tikz}
\definecolor{orcidgreen}{HTML}{A6CE39}%
\gdef\orcidlogo{\begin{tikzpicture}[baseline=-0.36ex]\fill[orcidgreen] (0,0) circle (0.5em);\node[text=white, font=\sffamily\bfseries\fontsize{5.6}{5.6}\selectfont, inner sep=0pt] at (0,0) {iD};\end{tikzpicture}}%
\usepackage{setspace}
\AtBeginDocument{\setlength{\parskip}{5pt plus 1pt}}

\begin{document}

\title[A reaction-rate criterion for the retention of metastable inorganic polymorphs]{A reaction-rate criterion for the retention of metastable inorganic polymorphs}

\author[1]{\fnm{Haiwen} \sur{Dai}\,\orcid{https://orcid.org/0000-0003-2379-5144}}
\author*[1]{\fnm{Kedar} \sur{Hippalgaonkar}\,\orcid{https://orcid.org/0000-0002-1270-9047}}\email{kedar@ntu.edu.sg}
\affil*[1]{\orgdiv{School of Materials Science and Engineering}, \orgname{Nanyang Technological University}, \orgaddress{\street{50 Nanyang Avenue}, \postcode{639798}, \country{Singapore}}}

\abstract{\unboldmath\onehalfspacing The energy above the ambient phase alone predicts whether a metastable polymorph survives with only about 65\% accuracy, a systematic limit set by neglecting transition kinetics. Here we introduce a polymorph decay network that combines the thermodynamic driving force $X$ with a kinetic reorganization energy $Y$ to find the cheapest decay channel of each polymorph. We curate 100 metastable polymorphs from the literature, 55 retained and 45 not retained at ambient conditions, and compute $Y$ with a rapid bond-valence $\times$ Harrison bond-energy model. A single boundary in the $(X, Y)$ plane classifies 99 of 100 polymorphs. The boundary, $Y_{\mathrm{crit}} = (\sqrt{y_0} + \sqrt{y_0 + 4X/c})^2/4$ with fitted $y_0 = 0.457$ eV/atom and $c = 0.174$, follows from the net rate over a Marcus barrier with a one-day lifetime as the retention threshold. All dynamically unstable hypothetical phases fall on the unretainable side, consistent with dynamical instability implying kinetic instability. Ambient retainability can thus be judged in about a minute per polymorph pair, without explicit barrier calculations.}

\maketitle

Many useful inorganic materials are not ground states. Diamond, cubic boron nitride, anatase and aragonite are metastable polymorphs that, once made, persist at ambient conditions even though another phase is more stable. Other polymorphs do not. Predicting which ones will persist has become pressing now that deep-learning searches and generative models propose candidate crystals by the million\cite{merchant2023,zeni2025}.

Retention is a question about a reaction: the transformation of the polymorph into a lower-energy phase. Its driving force is the energy difference between the initial and final states, and the barrier between them sets the forward and backward rates. A polymorph is retained only when the resulting net rate is negligible on the timescale of observation.

Existing approaches either capture only one side of this balance or are too costly for screening. The reaction energy measures the driving force\cite{sun2016,aykol2018} but ignores the barrier. It cannot explain why diamond and stishovite, far above their ground states, persist over geological time, whereas phases only a few meV/atom above theirs can transform within seconds. On our curated data set, it predicts retention correctly only about two times in three. The nudged elastic band method\cite{henkelman2000,sheppard2012} computes barriers on a firm theoretical footing, but it requires choosing a supercell and an atomic correspondence and optimizing each path, which remains costly even with machine-learned interatomic potentials (MLIPs)\cite{batatia2025a}. Rare-event methods such as forward-flux sampling\cite{allen2006} and transition-interface sampling\cite{vanerp2003} give the rate of a single transition, at a cost prohibitive for screening. Geometric measures of structural distance or symmetry along a transformation path\cite{stokes2002,wang2024} are physically sound but carry no energy. Yet the same displacement costs little across a weak contact and a great deal across a strong bond, so distance alone is a poor guide to retention.

Other work explains how a metastable phase can be helped to form or persist. Below a critical particle size or film thickness, a lower surface or interface energy can make a polymorph the stable phase, as for $\gamma$-alumina against corundum\cite{mchale1997,navrotsky2011} and for epitaxially stabilized oxides\cite{gorbenko2002}, and the choice of precursors can steer nucleation towards a metastable polymorph through the competition between reaction and surface energies\cite{zeng2024}. Such arguments decide which phase forms or is stable under given conditions, but they contain no barrier for its later decay, and size and epitaxial effects hold only while the small size or the substrate is present. Quenching and shock recovery act on the kinetics instead\cite{davenport1930,decarli1961}. Time--temperature--transformation diagrams rationalize quenching through nucleation and growth, but the interface and activation energies they require are measured material by material, so the outcome is known only after the experiment. What is missing is a fast, transferable criterion that turns two crystal structures into a rate, and the rate into a prediction of retention.

Here we treat the decay of a metastable polymorph as a reaction over a Marcus-type barrier\cite{marcus1956}, $\Delta G^\ddagger = (\lambda - X)^2/4\lambda$, where $X$ is the driving force and $\lambda$ the reorganization energy. Unlike the interface energy of nucleation theory, $\lambda$---the energy needed to distort the bonds of one structure into those of the other---can be computed from the two crystal structures, by weighting each bond-length change with a bond energy from a bond-valence $\times$ Harrison two-level model (hereafter the BV-Harrison method). Beyond database energies, no electronic-structure calculation is needed, and evaluating a pair of polymorphs takes about a minute. Because a polymorph decays through its cheapest channel, often into another metastable phase rather than the ground state, we evaluate all phases of a system together as a decay network (Fig. 1). A single threshold on the net rate, fitted once for all systems, then decides retention. We show that this threshold separates retained from unretained polymorphs across chemical families, hold it fixed to test it on unseen polymorphs, compare it with the dynamical stability of hypothetical phases, and use the bond-level form of $\lambda$ to ask what makes a polymorph retainable.

\begin{figure}[!tbp]
\centering
\includegraphics[width=\textwidth]{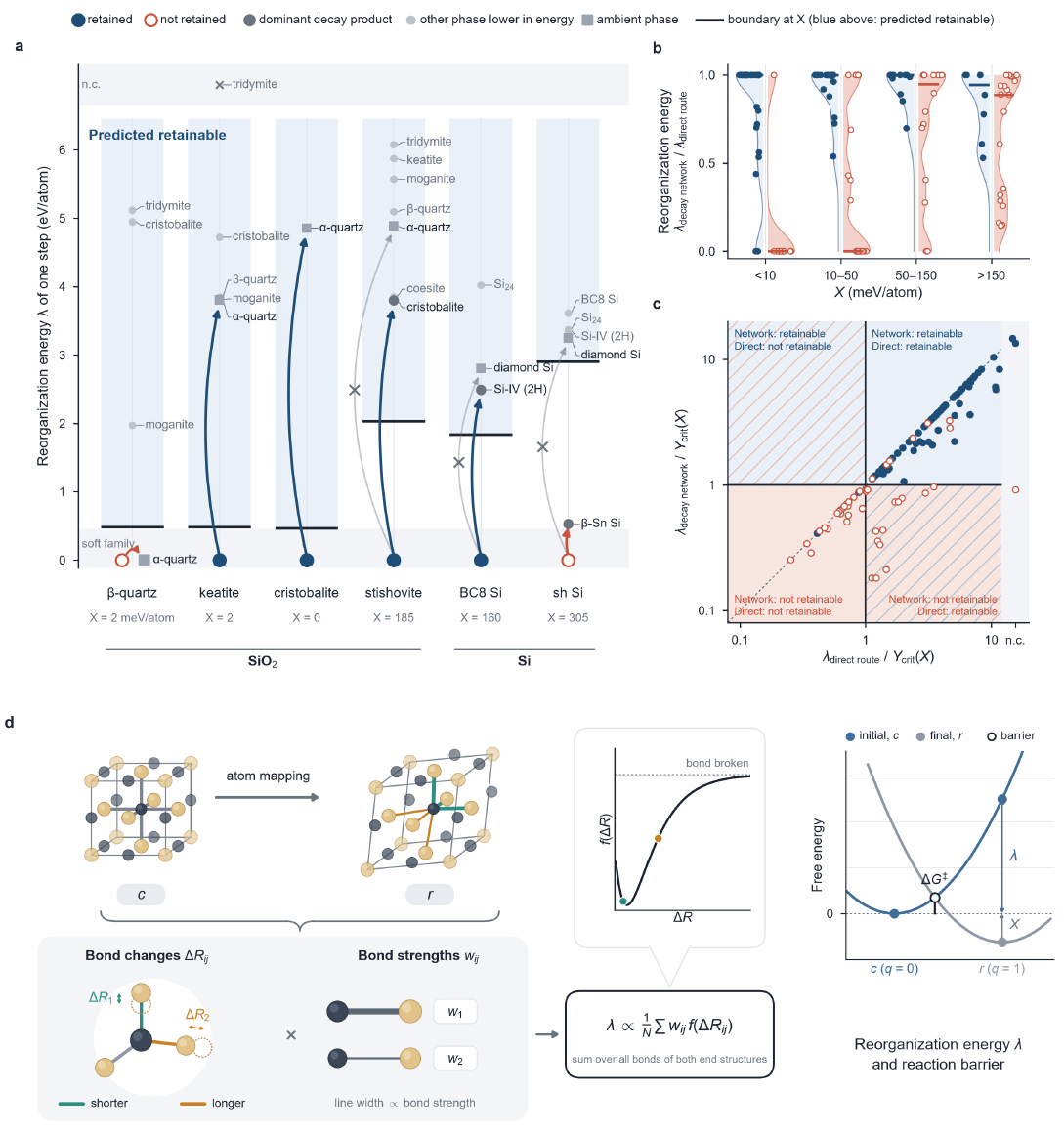}
\caption{\textbf{From two crystal structures to a decay rate.} \textbf{a}, Decay networks of four SiO$_{2}$ and two Si polymorphs. Each column starts from one metastable polymorph at $\lambda$ = 0 (filled blue, retained in bulk; open red, not retained) and places the lower-energy phases of its system at the reorganization energy $\lambda$ of a single step to them (square, ambient phase). The arc marks the dominant decay channel and ends at its product (dark grey); a crossed grey arc marks the direct route to the ambient phase where it is not dominant. Black bar, the boundary at the driving force $X$ of the polymorph; blue tint, predicted retainable. Grey bands, the soft family below $y_0$ (bottom) and phases without correspondence (n.c., top). \textbf{b}, Reorganization energy of the dominant channel relative to that of the direct route, binned by $X$, for the 146 polymorphs with a correspondence to the ambient phase; polymorphs in the family of the ambient phase lie at 0. Bars, medians. \textbf{c}, Direct route against decay network, each scaled by the boundary $Y_{\mathrm{crit}}(X)$, for the 120 polymorphs with $Y > 0$ (n.c., no correspondence along the direct route). All 16 polymorphs in the lower-right quadrant, retainable by the direct route but not by the network, are unretained. \textbf{d}, Method. An atom mapping between the initial (\textit{c}) and final (\textit{r}) structures gives the length change $\Delta R_{ij}$ of every bond. Each change is passed through a bond potential $f(\Delta R)$, weighted by the bond energy $w_{ij}$ and summed into $\lambda$ (bottom). Together with $X$, $\lambda$ sets the Marcus barrier $\Delta G^\ddagger$ (right).}\label{fig1}
\end{figure}

\section{Results}

For each polymorph, the driving force $X$ is its energy above the ambient phase. The reorganization energy $\lambda$ of a step to a lower-energy phase sums the energy cost of the length changes $\Delta R_{ij}$ of all bonds along an atomic correspondence, each scaled by its bond energy $w_{ij}$. Together, $X$ and $\lambda$ fix a Marcus barrier\cite{marcus1956} and the net rate $J$, the forward minus the backward rate. A polymorph is predicted to be retainable if its decay time $1/J$ exceeds one day. A polymorph need not, however, decay directly to the ambient phase. It can transform into any lower-energy phase\cite{ostwald1897}, and the fastest channel dominates. We therefore characterize each polymorph by $Y$, the $\lambda$ of its cheapest, or dominant, decay channel on the decay network of its system (Fig. 1a; Supplementary Note 1). This channel often ends at another metastable phase, especially at large $X$ (Fig. 1b), and overlooking it is costly: all 16 polymorphs predicted retainable by the direct route but not by the network are unretained (Fig. 1c). Fig. 1d summarizes the procedure.

We assembled 100 experimentally reported metastable polymorphs in 28 chemical systems (Fig. 2a), from covalent elements and metals to oxides, silicates, perovskites and chalcogenides (Fig. 2b). Each was labelled from the literature by fixed rules (Supplementary Methods 2; Dataset 1): retained (55) if it persists as a pure bulk phase at ambient conditions, and unretained (45) otherwise, including phases that survive only as nanocrystals, with dopants or as thin films. With $X$ from Materials Project energies\cite{jain2013} and $Y$ from the decay network of all lower-energy phases of each system (Methods), every polymorph can be placed on a map of the decay time $1/J$ (Fig. 2a).

\begin{figure}[!tbp]
\centering
\includegraphics[width=\textwidth]{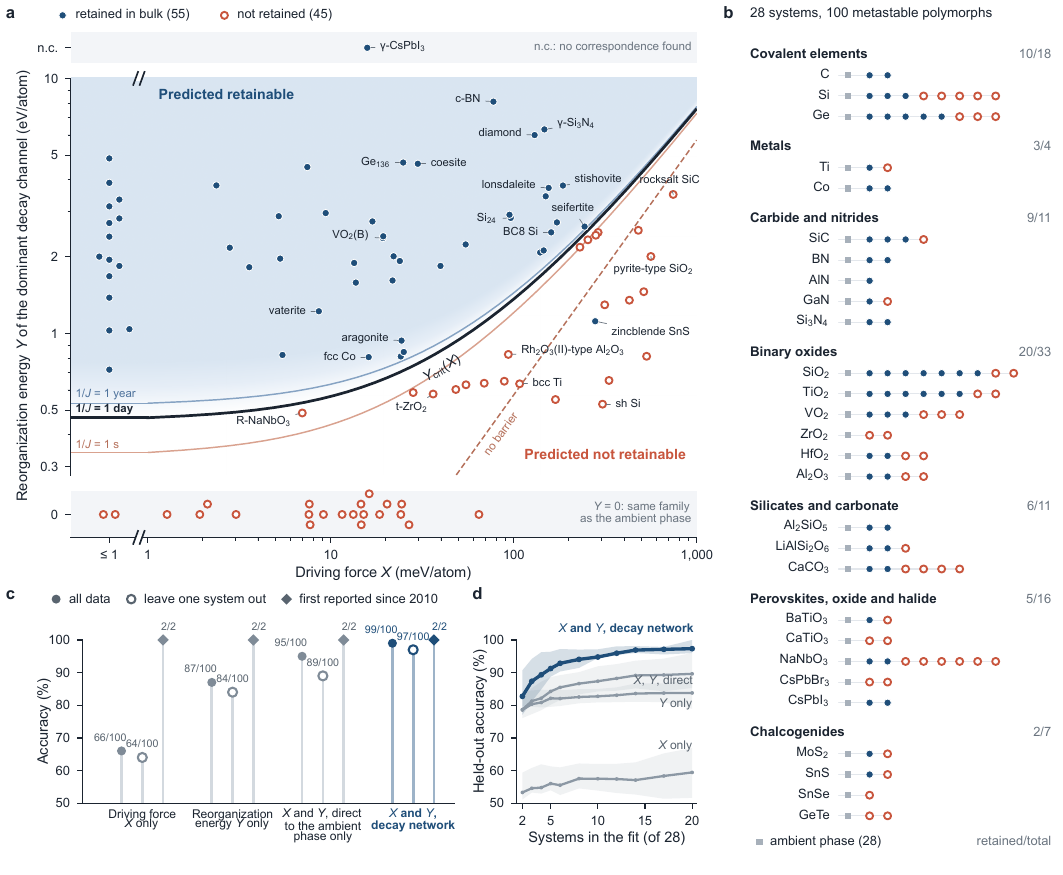}
\caption{\textbf{A single net-rate boundary separates retained and unretained polymorphs.} \textbf{a}, Reorganization energy $Y$ of the dominant decay channel against driving force $X$ for 100 metastable polymorphs in 28 systems (filled blue, retained in bulk; open red, not retained). Lines, contours of the decay time $1/J$ with the two fitted parameters; the one-day contour is the boundary $Y_{\mathrm{crit}}(X)$, above which polymorphs are predicted retainable. Dashed line, barrier-free limit. Strips: $X \le 1$ meV/atom (left), $Y = 0$, the structural family of the ambient phase (bottom), and no correspondence (n.c., top). \textbf{b}, The 28 systems by chemical class: ambient phase (grey square) and metastable polymorphs; numbers, retained/total. \textbf{c}, Accuracy of four models, $X$ only, $Y$ only, $X$ and $Y$ along the direct route to the ambient phase, and $X$ and $Y$ on the decay network (this work), for all data (filled circles), leaving one system out (open circles) and the polymorphs first reported since 2010 (diamond symbols). \textbf{d}, Held-out accuracy against the number of systems in the fit (mean of 200 random draws; band, 25--75\%).}\label{fig2}
\end{figure}

On this map, retained and unretained polymorphs fall on opposite sides of a single boundary, the one-day contour of $1/J$. Its position is set by two fitted numbers: $c$, which converts the BV-Harrison $Y$ to the Marcus energy scale ($cY$), and $n_c$, the number of atoms that move together in one transformation event (Methods). The boundary classifies 99 of the 100 polymorphs correctly, and 97 when each system in turn is held out of the fit; the one miss, zincblende SnS, lies close to it. It also predicts both retained polymorphs first reported since 2010, Si$_{24}$ and hexagonal diamond, to be retainable. Because the 1 s and 1 year contours run close to the boundary, the choice of observation time hardly matters.

Both coordinates are needed, and so is the network (Fig. 2c; Supplementary Table 1). The driving force alone, the usual stability metric\cite{sun2016}, classifies 66 polymorphs correctly, little better than calling all of them retained (55). The reorganization energy alone reaches 87. Taking $X$ and $Y$ along the direct route to the ambient phase gives 95 (89 with systems held out), against 99 (97) on the decay network. Held-out accuracy levels off once the fit includes about ten systems (Fig. 2d).

The separation is not peculiar to the BV-Harrison method. After refitting, other bond energies and bond potentials separate the polymorphs nearly as well (Supplementary Note 2). A tight-binding bond table preserves the ranking of $Y$ (Spearman $\rho$ = 0.95) and classifies 97 polymorphs correctly (Supplementary Fig. 1); spring, Lennard-Jones and attraction-only potentials reach 98--99 (Supplementary Fig. 2). The fit also needs no fine-tuning: the parameter sets that classify 99 correctly span 0.40--0.49 eV/atom in $y_0$, the plateau of the boundary, and 0.15--0.20 in $c$ (Supplementary Fig. 3; individual systems, Supplementary Fig. 4).

The criterion also gives barriers, not only a classification. With the fitted $c$, the Marcus barrier of the dominant channel, $(cY - X)^2/4cY$ per atom, agrees with an MLIP barrier computed independently along the same channel (Spearman $\rho$ = 0.85), and the two fall on the same side of the barrier implied by the boundary for 98 of 109 polymorphs (Supplementary Fig. 5). Below about 30 meV/atom, where 56 of them lie, their differences are within the error of the calculations. The BV-Harrison method reaches this estimate about 10$^{5}$ times faster. Excluding the atom mapping, which all methods share, it evaluates one correspondence in 0.8 ms on one CPU core, against 2 min on a GPU for the MLIP band; for a typical pair of polymorphs with 179 candidate correspondences, this is 0.15 s against 6 h, and a tight-binding bond table adds 0.6 s per phase (Supplementary Fig. 6).

To test the boundary beyond its training data, we labelled an extension set of 51 polymorphs (26 retained; Fig. 3a) in 30 systems, 29 of them new, from phosphides and intermetallics to hydrides and phosphates (Fig. 3b; Dataset 2). With the boundary held fixed, 41 of the 51 are classified correctly (Fig. 3a).

\begin{figure}[!tbp]
\centering
\includegraphics[width=\textwidth]{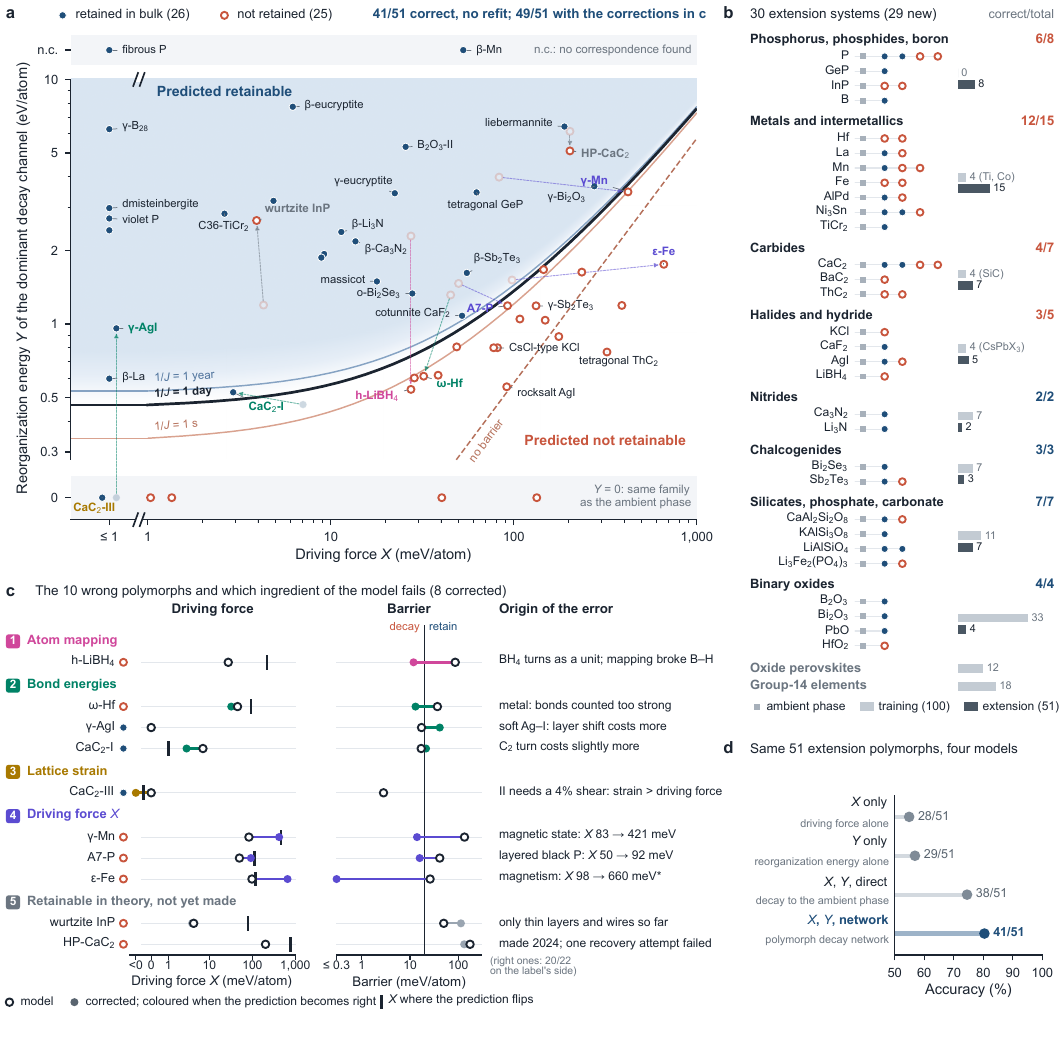}
\caption{\textbf{The frozen boundary on 51 unseen polymorphs.} \textbf{a}, As Fig. 2a for the extension set, with the boundary of Fig. 2 unchanged. Misclassified polymorphs are named in the colour of their origin in \textbf{c}; faint points and dashed arrows lead from the model position to the corrected one. \textbf{b}, The 30 extension systems (29 new) by chemical class; numbers, correct/total (blue, all correct; red, at least one wrong); bars, polymorphs per class in the training (light) and extension (dark) sets. \textbf{c}, The ten misclassified polymorphs, grouped by the origin of the error. Left, driving force (open circle, model; filled circle, corrected, coloured when the prediction becomes right; tick, the $X$ at which the prediction flips). Middle, barrier per atom on the scale of the boundary (open circle, BV-Harrison method; filled circle, corrected). Right, the origin; asterisk, the r$^{2}$SCAN value for $\varepsilon$-Fe is uncertain (Supplementary Note 3). \textbf{d}, Accuracy of the four models of Fig. 2c on the same 51 polymorphs.}\label{fig3}
\end{figure}

The ten errors are instructive. Because every input of the criterion has a physical meaning, each error can be traced to a probable cause (Fig. 3c; Supplementary Figs. 7--10). Five lie in the reorganization energy. The archived correspondence for h-LiBH$_{4}$ breaks B--H bonds, whereas the BH$_{4}$ unit rotates as a whole. The BV-Harrison method probably overestimates the metal--metal bonds of $\omega$-Hf, and it underestimates the cost of the Ag--I layer shift in $\gamma$-AgI and of the C$_{2}$ rotation in CaC$_{2}$-I. CaC$_{2}$-III requires a 4\% shear whose elastic energy exceeds its driving force. Three errors lie in the driving force, because the generalized gradient approximation (GGA) is unreliable for magnetic $\gamma$-Mn and $\varepsilon$-Fe and for layered A7 phosphorus. With r$^{2}$SCAN\cite{furness2020}, their $X$ rises from 83 to 421, from 98 to 660 and from 50 to 92 meV/atom, respectively (Dataset 3; Supplementary Note 3), although for the two magnetic phases the corrected value depends on the functional. The remaining two, wurtzite InP and high-pressure CaC$_{2}$, lie well above the boundary ($Y/Y_{\mathrm{crit}} = 2.4$ and 2.8) and are labelled unretained because no bulk sample at ambient conditions has yet been reported.

We then replaced the suspected inputs post hoc, using a rigid-BH$_{4}$ correspondence for h-LiBH$_{4}$, the clamped elastic energy for CaC$_{2}$-III and, for the others, the r$^{2}$SCAN driving force, an MLIP barrier along the same channel, or both. All eight errors in the reorganization energy and the driving force move to the side of their label, raising the score to 49 of 51; CaC$_{2}$-I, $\gamma$-Mn and A7 phosphorus need both $X$ and the barrier corrected, the other five a single input. Only the inputs change; the frozen boundary does not. For comparison, on the same 51 polymorphs the driving force alone classifies 28 correctly, the reorganization energy alone 29 and the direct route 38 (Fig. 3d; Supplementary Table 2).

A low computed energy does not guarantee that a phase can exist. We selected 124 hypothetical Materials Project phases\cite{jain2013} of the 28 training systems, all within 0.10 eV/atom of the ambient phase (Supplementary Methods 6), and tested each for dynamical stability by relaxing a perturbed supercell with an MLIP\cite{batatia2025b}. Fourteen are saddle points, which relax into a lower-energy structure and are therefore dynamically unstable. The others showed no instability in this single test. We placed each saddle at the network edge along which it collapses and each of 107 local minima at its dominant decay channel to a lower known phase (three further minima could not be placed), and compared both with the frozen boundary (Fig. 4a).

\begin{figure}[!tbp]
\centering
\includegraphics[width=\textwidth]{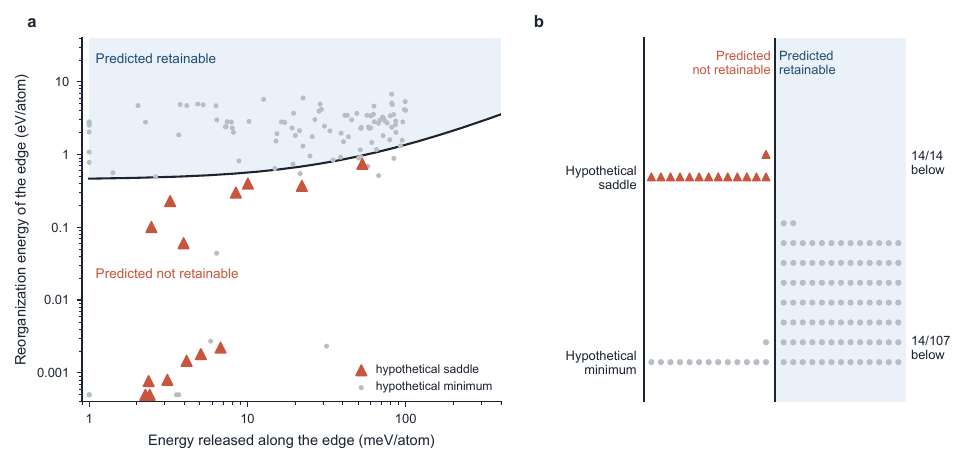}
\caption{\textbf{Hypothetical phases of the training systems.} \textbf{a}, Reorganization energy against the energy released along one network edge for the hypothetical Materials Project phases of the 28 training systems: saddles in the MLIP test (red triangles), placed at the edge along which they collapse, and local minima (grey dots), placed at their dominant decay channel to a lower known phase. Line, the frozen boundary of Fig. 2; blue tint, predicted retainable. \textbf{b}, Counts: all 14 saddles and 14 of the 107 minima lie below the boundary.}\label{fig4}
\end{figure}

All 14 saddles fall below the boundary (Fig. 4b). Two independent tests, MLIP relaxation and the BV-Harrison rate, thus agree that these phases cannot persist. The kinetic criterion is, however, the more demanding of the two: 14 of the 107 local minima also fall below the boundary. These showed no instability in the test, yet lie only one cheap step from a known phase. Beyond thermodynamic and dynamical stability, the reorganization energy to the known phases can therefore act as a reaction distance that decides whether a computed polymorph persists once formed.

\section{Discussion}

What, chemically, makes a polymorph retainable? We grouped all 151 training and extension polymorphs into eight bonding families (Fig. 5a; Supplementary Methods 7). In every family, the retained polymorphs have the larger median $Y$ and need a larger root-mean-square bond-length change to leave their structure, and in seven of the eight their median coordination is lower, though the two distributions overlap. Other quantities are less consistent. The driving force $X$ is lower for the retained polymorphs in six families but higher among chalcogenides and silicates, and the mean bond energies of retained and unretained polymorphs overlap strongly within families. The fraction retained ranges from 3/12 in perovskite oxides to 23/37 in both binary oxides and sp$^{3}$ covalent solids. Retention follows the decay path, not the chemical family.

\begin{figure}[!tbp]
\centering
\includegraphics[width=\textwidth]{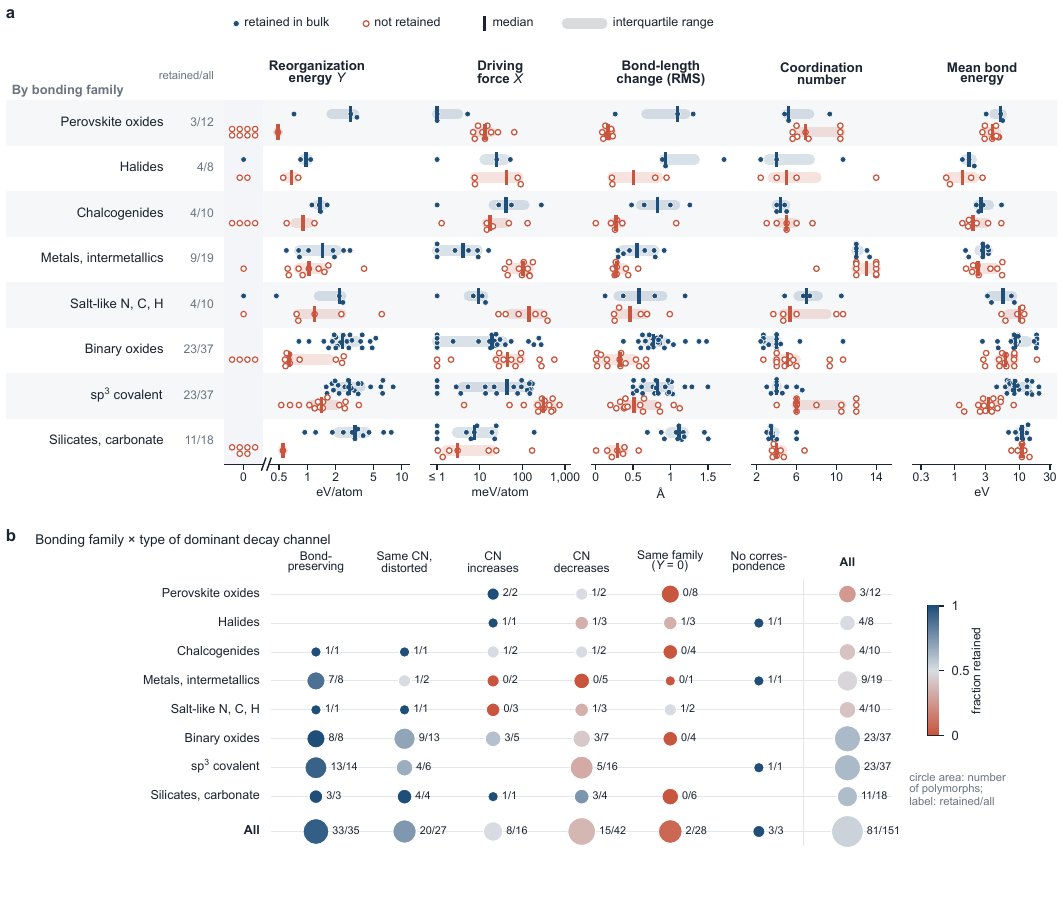}
\caption{\textbf{Retention across bonding families and decay mechanisms.} \textbf{a}, The 151 training and extension polymorphs by bonding family (retained/all): reorganization energy $Y$ of the dominant decay channel (left strip, $Y = 0$), driving force $X$, root-mean-square bond-length change of the first step out of the phase, coordination number and mean bond energy. Retained (filled blue) and unretained (open red) polymorphs are shown separately with their median (bar) and interquartile range (band); three polymorphs without correspondence are omitted. \textbf{b}, Fraction retained (colour) and number of polymorphs (circle area) by bonding family and type of dominant decay channel; labels, retained/all.}\label{fig5}
\end{figure}

At the two extremes, the type of dominant decay channel nearly decides retention (Fig. 5b). Polymorphs in the same structural family as their ambient phase ($Y = 0$), mostly tilt and displacive variants, are almost never retained (2 of 28) and account for eight of the nine unretained perovskite oxides. Polymorphs whose decay keeps the first coordination shell and changes only the stacking or connectivity (bond-preserving decay) are almost always retained (33 of 35). The four exceptions are all among the errors in Fig. 3c: $\gamma$-AgI and CaC$_{2}$-III are retained despite $Y = 0$, and wurtzite InP and $\gamma$-Mn are unretained despite a bond-preserving decay.

The 85 polymorphs in between need the full criterion: their dominant channel distorts bonds at constant coordination (20 of 27 retained), raises the coordination (8 of 16) or lowers it (15 of 42). Within the first of these classes, the retained polymorphs have a much smaller $X$ (median 7 against 108 meV/atom). The rocksalt phases of AlN, GaN, SiC, InP and AgI all decay by reducing the coordination from six to four; only AlN lies above the boundary, and only AlN is retained. Taken together, these trends show that a polymorph only a small displacement or a densification away from a lower phase rarely survives.

Retained polymorphs have stronger bonds: their median mean bond energy is about twice that of the unretained ones (8.4 against 4.4 eV; Fig. 5a). Bond energy alone, without any reorganization energy, already gives a dividing line, $X^* \propto e^{2.3}$, in the plane of the mean bond energy $e$ and the driving force (Fig. 6a): more strongly bonded phases tolerate larger driving forces. Fitted on the training polymorphs with $Y > 0$, this line places 30 of 43 extension polymorphs correctly, against 35 of 43 for the full criterion. The reorganization energy $Y$ rises with $e$ but scatters widely (Fig. 6b). Strong bonds help, but they do not decide retention on their own.

\begin{figure}[!tbp]
\centering
\includegraphics[width=\textwidth]{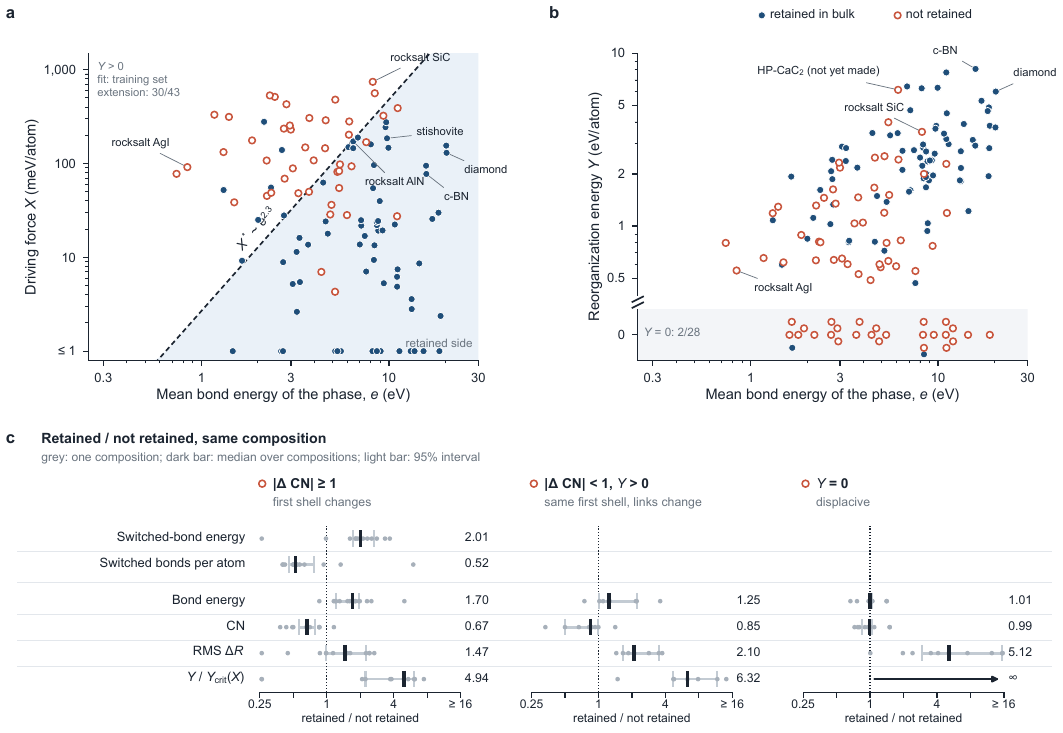}
\caption{\textbf{Bond strength and distance behind retention.} \textbf{a}, Driving force against the mean bond energy $e$ of the phase for polymorphs with $Y > 0$ (filled blue, retained in bulk; open red, not retained). Dashed line, the boundary $X^* \propto e^{2.3}$ fitted on the training polymorphs without the reorganization energy; blue tint, retained side. \textbf{b}, Reorganization energy $Y$ against $e$; bottom strip, $Y = 0$. \textbf{c}, Ratio of the retained to the unretained median for polymorphs of the same composition, grouped by how the unretained polymorph decays: by changing its first coordination shell ($|\Delta CN| \ge 1$), with the same first shell and a barrier ($|\Delta CN| < 1$, $Y > 0$), or displacively ($Y = 0$). Rows: energy and number per atom of the switched bonds (length change above 0.3 \AA{}; first group only), mean bond energy, coordination number, root-mean-square bond-length change and $Y/Y_{\mathrm{crit}}(X)$ (infinite for $Y = 0$). Grey points, single compositions; dark bar, median over compositions; light bar, 95\% bootstrap interval.}\label{fig6}
\end{figure}

Comparing retained and unretained polymorphs of the same composition shows when bond strength matters (Fig. 6c). Where the unretained polymorph decays by changing its first coordination shell ($|\Delta CN| \ge 1$, reconstructive; 14 compositions, 12 with switched bonds on both sides), the bonds that the retained polymorph must switch are twice as strong (2.0$\times$; 95\% interval 1.7--2.7) but only half as many per atom (0.52$\times$; 0.46--0.77). The retained polymorph is held together by a few strong bonds, the unretained one by many weak ones. Where the first shell is preserved, the difference in bond energy and coordination shrinks ($Y > 0$) or vanishes ($Y = 0$), and geometry takes over: the retained polymorph then needs a 2.1 and 5.1 times larger root-mean-square bond-length change, respectively, to leave its structure.

Bond strength thus matters where bonds must break, and distance where the topology is kept. Because the reorganization energy weights every bond-length change by its bond energy, it captures both. This is why it transfers across chemistries, whereas bond strength, coordination or driving force alone do not.

\section{Conclusion}

Whether a metastable polymorph, once made, persists at ambient conditions is a kinetic question, and we have answered it with two physical quantities and two fitted numbers. A single contour of the Marcus-type net rate, a decay time of one day, separates 99 of 100 curated polymorphs (97 with each system held out), whereas the driving force $X$ alone separates 66. The driving force a polymorph can sustain without decaying grows with its reorganization energy $Y$. Because a polymorph decays through its cheapest channel, often into another metastable phase, comparing a candidate only with its ground state overestimates its lifetime.

The criterion transfers. Held fixed, it classifies 41 of 51 polymorphs in 30 systems, and post hoc correction of the inputs behind eight of the ten errors raises this to 49 of 51. Tight-binding bond energies and three other bond potentials separate the polymorphs nearly as well, and independent MLIP barriers agree with its barrier estimates. The BV-Harrison energies are least reliable for metal--metal bonds and for soft motions such as layer shifts and molecular-ion rotations; there, tight-binding energies can be used instead. Every dynamically unstable hypothetical phase falls below the boundary, but so do 14 of the 107 minima that showed no dynamical instability. Dynamical stability is necessary for retention but not sufficient, and the criterion supplies the missing kinetic condition. Because hypothetical phases carry no retention labels, this comparison is a consistency check rather than a systematic validation.

Chemically, retained polymorphs are held by fewer but stronger bonds where the coordination changes, and lie further from their decay product in geometry where the topology is kept. A metastable target is therefore likely to persist if its decay requires breaking strong bonds or a large collective displacement.

The BV-Harrison method evaluates a pair of polymorphs in about a minute on a single CPU core, with no relaxation, path search or electronic-structure calculation, and, given the atomic correspondences, estimates their barriers about 10$^{5}$ times faster than an MLIP nudged elastic band. The criterion can therefore follow thermodynamic and synthesizability screening of entire databases, separating candidates that would persist as bulk phases from those that would need a substrate, dopants or small size.

\FloatBarrier

\section{Methods}
\subsection{Overview of the approach}

The method predicts whether a metastable polymorph, once formed, survives at ambient conditions from two quantities. The first is the thermodynamic driving force $X_p$, the energy of polymorph $p$ above the ambient phase of its chemical system:

\begin{equation}
X_p = \max\left(E_p - E_{\mathrm{amb}},\ 0\right)
\end{equation}

The second is a reorganization energy in the sense of Marcus theory\cite{marcus1956}, the energy needed to deform the bond network of one structure into the geometry of the other:

\begin{equation}
\lambda(\alpha, \beta) = \min_k \frac{1}{4N} \sum_{(ij)} w_{ij} \left[1 - \exp\left(-\frac{\Delta R_{ij}^{(k)}}{2B_{ij}}\right)\right]^2
\end{equation}

where the sum runs over the bonds of both end structures, $N$ is the number of atoms of their common cell and the minimum is taken over the candidate mechanisms $k$. It needs two ingredients:

\begin{itemize}
\item (a) an atomic correspondence $k$ between the initial and final structures and the resulting change $\Delta R_{ij}$ of every bond length;
\item (b) a bond energy $w_{ij}$, with a length scale $B_{ij}$, that sets how much each bond costs to deform.
\end{itemize}

The reorganization energies of all polymorph pairs of a system form a polymorph decay network, and each polymorph is characterized by the reorganization energy $Y_p$ of its dominant (easiest) decay channel. $X_p$ and $Y_p$ give a net transformation rate $J$, and the polymorph is predicted to be retained if

\begin{equation}
1/J(X_p, Y_p) > t
\end{equation}

where $t$ is the observation time. Only two numbers, a scale factor of the reorganization energy and the size of the cooperatively moving unit, are fitted to experiment.

The calculation is organized in eight notebooks (Supplementary Code); their inputs and outputs are listed in Supplementary Table 3. Crystal structures and total energies are taken from the Materials Project\cite{jain2013} (database release 2026.04.13), which mixes GGA and GGA+U calculations\cite{jain2011}; for every phase the structure of the GGA energy task is used with its energy. The data sets and labels, the bond-valence parameter set, the validation, the extension set, the hypothetical phases, the chemistry analysis and the computational cost are described in Supplementary Methods 2--8.

\subsection{Atomic mapping and bond length variation $\Delta R_{ij}$}

A candidate mechanism is an atomic correspondence: a pairing of the atoms of the initial and final structures together with the lattice deformation that connects them. Atomic mapping is carried out in three steps (Notebooks 01, 02 and 05).

Step 1 (Notebook 01) reduces each structure to its primitive, Niggli-reduced cell\cite{krivy1976} with pymatgen\cite{ong2013} and assigns first-shell bonds: for every atom $i$, neighbours $j$ within 4.2 \AA{} are kept if

\begin{equation}
R_{ij} < (1 + \delta)\, d_{\min}(i), \qquad \delta = 0.25
\end{equation}

where $d_{\min}(i)$ is the shortest distance from atom $i$; a pair accepted from either atom counts as a bond of both. The same bond list defines the coordination numbers used in the chemistry analysis.

Step 2 (Notebook 02) enumerates the candidate correspondences between polymorphs $\alpha$ and $\beta$ with Crystmatch\cite{wang2024,wang2025}, which searches common supercells of

\begin{equation}
Z = \mu\, \mathrm{lcm}(n_\alpha, n_\beta)
\end{equation}

atoms, where $n$ is the number of atoms in a primitive cell and the multiplicity $\mu$ runs up to 3 (higher only for common cells of at most 24 atoms). For each sublattice match it returns the lattice deformation and the atomic pairing (shuffle) with the smallest displacement; both input orders are pooled. Each candidate is given as two end supercells in which atom $i$ of one becomes atom $i$ of the other, displaced by $\mathbf{D}_i$ in fractional coordinates. Candidates are not ranked at this stage, because neither strain nor displacement measures the energetic cost of a mechanism. Pairs without an admissible correspondence within the supercell limit are marked as having no correspondence.

Step 3 (Notebook 05) follows every first-shell bond of both end structures to the other structure. For a bond $i \to j$ of $\alpha$ with fractional bond vector $\mathbf{v}$, carried to the lattice $\mathbf{L}_\beta$ of $\beta$,

\begin{equation}
\Delta R_{ij} = \left\lVert (\mathbf{v} + \mathbf{D}_j - \mathbf{D}_i)\, \mathbf{L}_\beta \right\rVert - R_{ij}
\end{equation}

and the bonds of $\beta$ are carried back to $\alpha$ in the same way. Bonds present in only one structure are included, since they must be broken or formed. This description of a reconstructive mechanism by a lattice strain plus atomic shuffles follows Stokes and Hatch\cite{stokes2002}.

\subsection{Bond energy estimation $w_{ij}$ and reorganization energy $\lambda$}

The same change in length costs very different energies in a strong covalent bond and in a weak secondary contact, so every bond is given an energy scale. This is carried out in three steps (Notebooks 03, 04 and 06), which together form the BV-Harrison method.

Step 1 assigns a bond order to every bond through its bond valence\cite{pauling1929,brown1985,brown2009}:

\begin{equation}
s_{ij} = \exp\left(\frac{R_0 - R_{ij}}{b}\right), \qquad \sum_j s_{ij} = V_i
\end{equation}

The parameters $R_0$ and $b$ are tabulated so that the bond valences around each atom sum to its valence $V_i$, Pauling's electrostatic valence rule\cite{pauling1929} as generalized by Brown\cite{brown1985,brown2009}; $s_{ij}$ is therefore the share of the atom's valence carried by bond $ij$. The parameters are taken from bvparam2026\_poly, which keeps every entry of the IUCr compilation bvparm2020\cite{brown2020} and adds published and derived parameters for pairs missing from it, metal--metal bonds and homonuclear covalent bonds (Supplementary Methods 3).

Step 2 gives every bond an energy with Harrison's bond-orbital model\cite{harrison1980}, the splitting of the bonding and antibonding levels of two hybrid orbitals:

\begin{equation}
E_{ij} = 2\sqrt{V_2^2 + V_3^2}, \qquad V_2 = \frac{24.5\ \text{eV\,\AA}^2}{R_{ij}^2}, \qquad V_3 = \frac{|\chi_i - \chi_j|}{2}
\end{equation}

Here the covalent energy $V_2$ uses Harrison's universal coefficient for tetrahedral bonds\cite{froyen1979,harrison1989}, applied to all bonds, and the polar energy $V_3$ is approximated by half the difference of the Mulliken electronegativities\cite{mulliken1934} $\chi = (I + A)/2$ of the free atoms. Scaling this energy linearly by the bond order, the bond-energy--bond-order relation\cite{johnston1963} with unit exponent, gives the weight of each bond:

\begin{equation}
w_{ij} = s_{ij}\, E_{ij} = 2\, s_{ij} \sqrt{V_2^2 + V_3^2}
\end{equation}

The length scale $B_{ij}$ of each bond is the bond-valence decay length $b$ of its parameter row. The resulting bond table is the only interface between the bond energies and the later steps.

Step 3 (Notebook 06) treats each bond as a Morse well\cite{morse1929} of depth $w_{ij}$ and width $B_{ij}$ and, following Marcus theory\cite{marcus1956,marcus1985}, evaluates it at the midpoint of its deformation, where the initial and final wells cross in the harmonic limit:

\begin{equation}
u_{ij} = w_{ij}\left[1 - \exp\left(-\frac{\Delta R_{ij}}{2B_{ij}}\right)\right]^2
\end{equation}

Summed over the bonds of both end structures, normalized per atom and minimized over the candidate mechanisms, these energies give $\lambda(\alpha, \beta)$. This reorganization energy is unaligned: global factors of the construction, such as the midpoint factor and the overall bond-energy scale, are absorbed into one fitted scale factor. Pairs without atomic correspondence are marked unreachable.

The BV-Harrison method needs only bond lengths and tabulated atomic constants. One pair of polymorphs takes about one minute on one CPU core, mostly for the enumeration of correspondences (Supplementary Methods 8). Bond energies can also be obtained from a tight-binding Hamiltonian of the whole crystal\cite{slater1954,shi2004} or from crystal orbital Hamilton populations (COHP)\cite{dronskowski1993}. Replacing the bond table by one from Harrison's tight-binding model on the same bond list (Notebook 04T) changes the reorganization energies by a nearly uniform scale but keeps their ranking, and after refitting the two fitted numbers the training polymorphs are classified with similar accuracy (Supplementary Fig. 1). Replacing the Morse well by a harmonic spring, a Lennard-Jones well or an attraction-only potential also gives similar classification (Supplementary Fig. 2).

\subsection{Decay network and dominant decay channel $Y_p$}

A metastable polymorph can decay stepwise through any lower-energy polymorph (Ostwald's rule of stages\cite{ostwald1897}), and parallel channels add their rates, so its lifetime is set mainly by its easiest exit. The ambient phase and the labelled polymorphs of a system are therefore the nodes of a network whose edges carry $\lambda$. A polymorph and the lower polymorphs joined to it by edges cheaper than a threshold interconvert within the observation time and form one family $F(p)$, for example the $\alpha$ and $\beta$ forms of cristobalite; the family is the unit of retention. The dominant decay channel of polymorph $p$ is the cheapest edge leaving its family towards a lower-energy phase or the ambient phase:

\begin{equation}
Y_p = \min_{m \in F(p)}\ \min_{q \notin F(p),\ E_q < E_m\ \mathrm{or}\ q = \mathrm{amb}}\ \lambda(m, q)
\end{equation}

The channel is selected by its reorganization energy alone, and the rate uses the driving force $X_p$ towards the ambient phase; this is a simplifying assumption of the model. A polymorph whose family contains the ambient phase is assigned $Y_p = 0$. The family threshold is not an additional parameter: it equals the plateau $y_0$ of the decision boundary, because a downhill channel cheaper than $y_0$ is crossed within the observation time whatever its driving force. A polymorph without any correspondence to a lower phase is treated as retained. The direct route, used for comparison, takes only the edge to the ambient phase (Notebook 07).

\subsection{Reaction rate, decision boundary and fit}

Step 1 derives the net transformation rate of the dominant channel (Notebook 07 and its derivation notebook). The barrier of one transformation event is the crossing point of two parabolic free-energy surfaces offset by the driving force, as in Marcus theory\cite{marcus1956,marcus1993}, and is taken as zero beyond the crossing (the inverted region); one event moves a cooperative unit of $n_c$ atoms; and the net rate is the difference of the forward and backward transition-state rates\cite{eyring1935,evans1935,vineyard1957}, in the form that Wilson and Frenkel derived for crystal growth from the melt\cite{wilson1900,frenkel1932}:

\begin{equation}
J = \nu\, \exp\left[-\frac{n_c\,(cY - X)^2}{4 cY\, k_B T}\right]\left[1 - \exp\left(-\frac{n_c X}{k_B T}\right)\right]
\end{equation}

where $cY$ is the reorganization energy per atom on the Marcus energy scale, with a scale factor $c$ fitted below, the first exponential applies for $X < cY$ and is replaced by one beyond it, $\nu = 10^{13}$ s$^{-1}$ and $T = 300$ K. The second factor accounts for the backward rate; because the net rate vanishes at zero driving force, driving forces below 1 meV/atom are set to this value.

Step 2 derives the decision boundary and fits it to experiment. $Y_p$ enters the rate only through the product $cY_p$. Setting the lifetime $1/J$ equal to the observation time, $t = 1$ day, and solving for $Y$ gives the decision boundary:

\begin{equation}
\begin{aligned}
Y_{\mathrm{crit}}(X) &= \frac{1}{4}\left[\sqrt{y_0\, \phi(X)} + \sqrt{y_0\, \phi(X) + \frac{4X}{c}}\right]^2 \\
\phi(X) &= 1 + \frac{\ln\left[1 - (\nu t)^{-4X/(c\, y_0)}\right]}{\ln(\nu t)} \\
y_0 &= \frac{4 k_B T \ln(\nu t)}{n_c\, c}
\end{aligned}
\end{equation}

A polymorph is predicted to be retained if $Y_p > Y_{\mathrm{crit}}(X_p)$. The two fitted parameters are equivalently $(c, n_c)$ or $(c, y_0)$. The plateau $y_0$ is the smallest reorganization energy that retains a polymorph at small driving force, and it also serves as the family threshold; $c$ sets the slope at large driving force, where the transition becomes activationless and $Y_{\mathrm{crit}} \to X/c$. The backward-rate function $\phi$ stays within 0.4\% of one over the data set, so that the boundary is close to the closed form $Y_{\mathrm{crit}} = \frac{1}{4}(\sqrt{y_0} + \sqrt{y_0 + 4X/c})^2$. Both parameters are fitted to the retention labels of the training polymorphs by maximizing the number of correct predictions; the region of equal optima and the choice of $t$ are described in Supplementary Methods 4.

Notebook 08 applies the fitted boundary to GeTe as a worked example, without further fitting.

\subsection{Use of AI tools}

Large language model assistants were used during this work. Claude (Anthropic) and Codex (OpenAI) were used for polishing the paper and coding the scripts. The authors checked all code, data, results and text, and take full responsibility for the content.

\backmatter

\bmhead{Supplementary information}
The Supplementary Information (Supplementary Methods 1--8, Supplementary Notes 1--4, Supplementary Figs. 1--12 and Supplementary Tables 1--3) is not part of this preprint and will be released with the journal version. Datasets 1--6 and the notebooks are available from the corresponding author upon reasonable request.

\bmhead{Data availability}
The datasets of this study (Datasets 1--6: the training set, the extension set with its wrong predictions and MLIP barriers, the hypothetical candidates and the chemistry of all polymorphs) are available from the corresponding author upon reasonable request. The accuracy tables are provided as Supplementary Tables. Crystal structures and energies are available from the Materials Project (database release 2026.04.13). ICSD data were used only to identify the provenance of database entries and are not redistributed.

\bmhead{Code availability}
Notebooks 01--08, the two derivation notebooks, the bond-valence parameter set bvparam2026\_poly and the scripts that produce every figure are available from the corresponding author upon reasonable request. Entries taken from bvparm2020 are shared with its copyright notice and under its terms of use.

\bmhead{Funding}
We acknowledge funding from the Singapore National Research Foundation under its Campus for Research Excellence and Technological Enterprise (CREATE) programme, through the AI eXploration of Catalysis with Inorganics and Surfaces (AxCIS) programme (ISCE2 grant number SC22/24-7370EA). We also acknowledge the MAT-GDT Program at A*STAR via the AME Programmatic Fund by the Agency for Science, Technology and Research (A*STAR) under Grant No. M24N4b0034.

\bmhead{Author contributions}
H.D. conceived the idea, performed all calculations and analyses, and wrote the paper. K.H. advised on the work and provided funding.

\bmhead{Competing interests}
The authors declare no competing interests.


\begin{thebibliography}{10}
\expandafter\ifx\csname url\endcsname\relax
  \def\url#1{\burl{#1}}\fi
\expandafter\ifx\csname urlprefix\endcsname\relax\def\urlprefix{URL }\fi
\providecommand{\bibinfo}[2]{#2}
\providecommand{\eprint}[2][]{\url{#2}}
\providecommand{\doi}[1]{\url{https://doi.org/#1}}
\bibcommenthead

\bibitem{merchant2023}
\bibinfo{author}{Merchant, A.} \emph{et~al.}
\newblock \bibinfo{title}{{Scaling deep learning for materials discovery}}.
\newblock \emph{\bibinfo{journal}{Nature}} \textbf{\bibinfo{volume}{624}},
  \bibinfo{pages}{80--85} (\bibinfo{year}{2023}).

\bibitem{zeni2025}
\bibinfo{author}{Zeni, C.} \emph{et~al.}
\newblock \bibinfo{title}{{A generative model for inorganic materials design}}.
\newblock \emph{\bibinfo{journal}{Nature}} \textbf{\bibinfo{volume}{639}},
  \bibinfo{pages}{624--632} (\bibinfo{year}{2025}).

\bibitem{sun2016}
\bibinfo{author}{Sun, W.} \emph{et~al.}
\newblock \bibinfo{title}{{The thermodynamic scale of inorganic crystalline
  metastability}}.
\newblock \emph{\bibinfo{journal}{Sci. Adv.}} \textbf{\bibinfo{volume}{2}},
  \bibinfo{pages}{e1600225} (\bibinfo{year}{2016}).

\bibitem{aykol2018}
\bibinfo{author}{Aykol, M.}, \bibinfo{author}{Dwaraknath, S.~S.},
  \bibinfo{author}{Sun, W.} \& \bibinfo{author}{Persson, K.~A.}
\newblock \bibinfo{title}{{Thermodynamic limit for synthesis of metastable
  inorganic materials}}.
\newblock \emph{\bibinfo{journal}{Sci. Adv.}} \textbf{\bibinfo{volume}{4}},
  \bibinfo{pages}{eaaq0148} (\bibinfo{year}{2018}).

\bibitem{henkelman2000}
\bibinfo{author}{Henkelman, G.}, \bibinfo{author}{Uberuaga, B.~P.} \&
  \bibinfo{author}{J\'{o}nsson, H.}
\newblock \bibinfo{title}{{A climbing image nudged elastic band method for
  finding saddle points and minimum energy paths}}.
\newblock \emph{\bibinfo{journal}{J. Chem. Phys.}}
  \textbf{\bibinfo{volume}{113}}, \bibinfo{pages}{9901--9904}
  (\bibinfo{year}{2000}).

\bibitem{sheppard2012}
\bibinfo{author}{Sheppard, D.}, \bibinfo{author}{Xiao, P.},
  \bibinfo{author}{Chemelewski, W.}, \bibinfo{author}{Johnson, D.~D.} \&
  \bibinfo{author}{Henkelman, G.}
\newblock \bibinfo{title}{{A generalized solid-state nudged elastic band
  method}}.
\newblock \emph{\bibinfo{journal}{J. Chem. Phys.}}
  \textbf{\bibinfo{volume}{136}}, \bibinfo{pages}{074103}
  (\bibinfo{year}{2012}).

\bibitem{batatia2025a}
\bibinfo{author}{Batatia, I.} \emph{et~al.}
\newblock \bibinfo{title}{{A foundation model for atomistic materials
  chemistry}}.
\newblock \emph{\bibinfo{journal}{J. Chem. Phys.}}
  \textbf{\bibinfo{volume}{163}}, \bibinfo{pages}{184110}
  (\bibinfo{year}{2025}).

\bibitem{allen2006}
\bibinfo{author}{Allen, R.~J.}, \bibinfo{author}{Frenkel, D.} \&
  \bibinfo{author}{ten Wolde, P.~R.}
\newblock \bibinfo{title}{{Simulating rare events in equilibrium or
  nonequilibrium stochastic systems}}.
\newblock \emph{\bibinfo{journal}{J. Chem. Phys.}}
  \textbf{\bibinfo{volume}{124}}, \bibinfo{pages}{024102}
  (\bibinfo{year}{2006}).

\bibitem{vanerp2003}
\bibinfo{author}{van Erp, T.~S.}, \bibinfo{author}{Moroni, D.} \&
  \bibinfo{author}{Bolhuis, P.~G.}
\newblock \bibinfo{title}{{A novel path sampling method for the calculation of
  rate constants}}.
\newblock \emph{\bibinfo{journal}{J. Chem. Phys.}}
  \textbf{\bibinfo{volume}{118}}, \bibinfo{pages}{7762--7774}
  (\bibinfo{year}{2003}).

\bibitem{stokes2002}
\bibinfo{author}{Stokes, H.~T.} \& \bibinfo{author}{Hatch, D.~M.}
\newblock \bibinfo{title}{{Procedure for obtaining microscopic mechanisms of
  reconstructive phase transitions in crystalline solids}}.
\newblock \emph{\bibinfo{journal}{Phys. Rev. B}} \textbf{\bibinfo{volume}{65}},
  \bibinfo{pages}{144114} (\bibinfo{year}{2002}).

\bibitem{wang2024}
\bibinfo{author}{Wang, F.-C.}, \bibinfo{author}{Ye, Q.-J.},
  \bibinfo{author}{Zhu, Y.-C.} \& \bibinfo{author}{Li, X.-Z.}
\newblock \bibinfo{title}{{Crystal-structure matches in solid-solid phase
  transitions}}.
\newblock \emph{\bibinfo{journal}{Phys. Rev. Lett.}}
  \textbf{\bibinfo{volume}{132}}, \bibinfo{pages}{086101}
  (\bibinfo{year}{2024}).

\bibitem{mchale1997}
\bibinfo{author}{McHale, J.~M.}, \bibinfo{author}{Auroux, A.},
  \bibinfo{author}{Perrotta, A.~J.} \& \bibinfo{author}{Navrotsky, A.}
\newblock \bibinfo{title}{{Surface energies and thermodynamic phase stability
  in nanocrystalline aluminas}}.
\newblock \emph{\bibinfo{journal}{Science}} \textbf{\bibinfo{volume}{277}},
  \bibinfo{pages}{788--791} (\bibinfo{year}{1997}).

\bibitem{navrotsky2011}
\bibinfo{author}{Navrotsky, A.}
\newblock \bibinfo{title}{{Nanoscale effects on thermodynamics and phase
  equilibria in oxide systems}}.
\newblock \emph{\bibinfo{journal}{ChemPhysChem}} \textbf{\bibinfo{volume}{12}},
  \bibinfo{pages}{2207--2215} (\bibinfo{year}{2011}).

\bibitem{gorbenko2002}
\bibinfo{author}{Gorbenko, O.~{\relax Yu}.}, \bibinfo{author}{Samoilenkov,
  S.~V.}, \bibinfo{author}{Graboy, I.~E.} \& \bibinfo{author}{Kaul, A.~R.}
\newblock \bibinfo{title}{{Epitaxial stabilization of oxides in thin films}}.
\newblock \emph{\bibinfo{journal}{Chem. Mater.}} \textbf{\bibinfo{volume}{14}},
  \bibinfo{pages}{4026--4043} (\bibinfo{year}{2002}).

\bibitem{zeng2024}
\bibinfo{author}{Zeng, Y.} \emph{et~al.}
\newblock \bibinfo{title}{{Selective formation of metastable polymorphs in
  solid-state synthesis}}.
\newblock \emph{\bibinfo{journal}{Sci. Adv.}} \textbf{\bibinfo{volume}{10}},
  \bibinfo{pages}{eadj5431} (\bibinfo{year}{2024}).

\bibitem{davenport1930}
\bibinfo{author}{Davenport, E.~S.} \& \bibinfo{author}{Bain, E.~C.}
\newblock \bibinfo{title}{{Transformation of austenite at constant subcritical
  temperatures}}.
\newblock \emph{\bibinfo{journal}{Trans. Am. Inst. Min. Metall. Eng.}}
  \textbf{\bibinfo{volume}{90}}, \bibinfo{pages}{117--154}
  (\bibinfo{year}{1930}).
\newblock \bibinfo{note}{Reprinted in \textit{Metall. Trans.} \textbf{1},
  3503--3530 (1970), \url{https://doi.org/10.1007/BF03037892}}.

\bibitem{decarli1961}
\bibinfo{author}{DeCarli, P.~S.} \& \bibinfo{author}{Jamieson, J.~C.}
\newblock \bibinfo{title}{{Formation of diamond by explosive shock}}.
\newblock \emph{\bibinfo{journal}{Science}} \textbf{\bibinfo{volume}{133}},
  \bibinfo{pages}{1821--1822} (\bibinfo{year}{1961}).

\bibitem{marcus1956}
\bibinfo{author}{Marcus, R.~A.}
\newblock \bibinfo{title}{{On the theory of oxidation-reduction reactions
  involving electron transfer. I}}.
\newblock \emph{\bibinfo{journal}{J. Chem. Phys.}}
  \textbf{\bibinfo{volume}{24}}, \bibinfo{pages}{966--978}
  (\bibinfo{year}{1956}).

\bibitem{ostwald1897}
\bibinfo{author}{Ostwald, W.}
\newblock \bibinfo{title}{{Studien \"{u}ber die Bildung und Umwandlung fester
  K\"{o}rper. 1. Abhandlung: \"{U}bers\"{a}ttigung und \"{U}berkaltung}}.
\newblock \emph{\bibinfo{journal}{Z. Phys. Chem.}}
  \textbf{\bibinfo{volume}{22}}, \bibinfo{pages}{289--330}
  (\bibinfo{year}{1897}).

\bibitem{jain2013}
\bibinfo{author}{Jain, A.} \emph{et~al.}
\newblock \bibinfo{title}{{Commentary: The Materials Project: a materials
  genome approach to accelerating materials innovation}}.
\newblock \emph{\bibinfo{journal}{APL Mater.}} \textbf{\bibinfo{volume}{1}},
  \bibinfo{pages}{011002} (\bibinfo{year}{2013}).

\bibitem{furness2020}
\bibinfo{author}{Furness, J.~W.}, \bibinfo{author}{Kaplan, A.~D.},
  \bibinfo{author}{Ning, J.}, \bibinfo{author}{Perdew, J.~P.} \&
  \bibinfo{author}{Sun, J.}
\newblock \bibinfo{title}{{Accurate and numerically efficient r$^{2}$SCAN
  meta-generalized gradient approximation}}.
\newblock \emph{\bibinfo{journal}{J. Phys. Chem. Lett.}}
  \textbf{\bibinfo{volume}{11}}, \bibinfo{pages}{8208--8215}
  (\bibinfo{year}{2020}).

\bibitem{batatia2025b}
\bibinfo{author}{Batatia, I.} \emph{et~al.}
\newblock \bibinfo{title}{{Cross learning between electronic structure theories
  for unifying molecular, surface, and inorganic crystal foundation force
  fields}}.
\newblock \bibinfo{howpublished}{Preprint at
  \url{https://doi.org/10.48550/arXiv.2510.25380}} (\bibinfo{year}{2025}).

\bibitem{jain2011}
\bibinfo{author}{Jain, A.} \emph{et~al.}
\newblock \bibinfo{title}{{Formation enthalpies by mixing GGA and GGA+U
  calculations}}.
\newblock \emph{\bibinfo{journal}{Phys. Rev. B}} \textbf{\bibinfo{volume}{84}},
  \bibinfo{pages}{045115} (\bibinfo{year}{2011}).

\bibitem{krivy1976}
\bibinfo{author}{K\v{r}iv\'{y}, I.} \& \bibinfo{author}{Gruber, B.}
\newblock \bibinfo{title}{{A unified algorithm for determining the reduced
  (Niggli) cell}}.
\newblock \emph{\bibinfo{journal}{Acta Crystallogr. A}}
  \textbf{\bibinfo{volume}{32}}, \bibinfo{pages}{297--298}
  (\bibinfo{year}{1976}).

\bibitem{ong2013}
\bibinfo{author}{Ong, S.~P.} \emph{et~al.}
\newblock \bibinfo{title}{{Python Materials Genomics (pymatgen): a robust,
  open-source python library for materials analysis}}.
\newblock \emph{\bibinfo{journal}{Comput. Mater. Sci.}}
  \textbf{\bibinfo{volume}{68}}, \bibinfo{pages}{314--319}
  (\bibinfo{year}{2013}).

\bibitem{wang2025}
\bibinfo{author}{Wang, F.-C.}, \bibinfo{author}{Ye, Q.-J.},
  \bibinfo{author}{Zhu, Y.-C.} \& \bibinfo{author}{Li, X.-Z.}
\newblock \bibinfo{title}{{Classification and enumeration of solid-solid phase
  transition mechanisms}}.
\newblock \emph{\bibinfo{journal}{Phys. Rev. B}}
  \textbf{\bibinfo{volume}{112}}, \bibinfo{pages}{144108}
  (\bibinfo{year}{2025}).

\bibitem{pauling1929}
\bibinfo{author}{Pauling, L.}
\newblock \bibinfo{title}{{The principles determining the structure of complex
  ionic crystals}}.
\newblock \emph{\bibinfo{journal}{J. Am. Chem. Soc.}}
  \textbf{\bibinfo{volume}{51}}, \bibinfo{pages}{1010--1026}
  (\bibinfo{year}{1929}).

\bibitem{brown1985}
\bibinfo{author}{Brown, I.~D.} \& \bibinfo{author}{Altermatt, D.}
\newblock \bibinfo{title}{{Bond-valence parameters obtained from a systematic
  analysis of the Inorganic Crystal Structure Database}}.
\newblock \emph{\bibinfo{journal}{Acta Crystallogr. B}}
  \textbf{\bibinfo{volume}{41}}, \bibinfo{pages}{244--247}
  (\bibinfo{year}{1985}).

\bibitem{brown2009}
\bibinfo{author}{Brown, I.~D.}
\newblock \bibinfo{title}{{Recent developments in the methods and applications
  of the bond valence model}}.
\newblock \emph{\bibinfo{journal}{Chem. Rev.}} \textbf{\bibinfo{volume}{109}},
  \bibinfo{pages}{6858--6919} (\bibinfo{year}{2009}).

\bibitem{brown2020}
\bibinfo{author}{Brown, I.~D.}
\newblock \bibinfo{title}{{Accumulated Table of Bond Valence Parameters
  (bvparm2020.cif)}}.
\newblock \bibinfo{howpublished}{International Union of Crystallography}
  (\bibinfo{year}{2020}).
\newblock
  \urlprefix\url{https://www.iucr.org/what-we-do/digital-standards/data/datasets/bond-valence-parameters}.

\bibitem{harrison1980}
\bibinfo{author}{Harrison, W.~A.}
\newblock \emph{\bibinfo{title}{{Electronic Structure and the Properties of
  Solids: The Physics of the Chemical Bond}}}  (\bibinfo{publisher}{W. H.
  Freeman}, \bibinfo{year}{1980}).

\bibitem{froyen1979}
\bibinfo{author}{Froyen, S.} \& \bibinfo{author}{Harrison, W.~A.}
\newblock \bibinfo{title}{{Elementary prediction of linear combination of
  atomic orbitals matrix elements}}.
\newblock \emph{\bibinfo{journal}{Phys. Rev. B}} \textbf{\bibinfo{volume}{20}},
  \bibinfo{pages}{2420--2422} (\bibinfo{year}{1979}).

\bibitem{harrison1989}
\bibinfo{author}{Harrison, W.~A.}
\newblock \bibinfo{title}{{Tight-binding theory of molecules and solids}}.
\newblock \emph{\bibinfo{journal}{Pure Appl. Chem.}}
  \textbf{\bibinfo{volume}{61}}, \bibinfo{pages}{2161--2169}
  (\bibinfo{year}{1989}).

\bibitem{mulliken1934}
\bibinfo{author}{Mulliken, R.~S.}
\newblock \bibinfo{title}{{A new electroaffinity scale; together with data on
  valence states and on valence ionization potentials and electron
  affinities}}.
\newblock \emph{\bibinfo{journal}{J. Chem. Phys.}}
  \textbf{\bibinfo{volume}{2}}, \bibinfo{pages}{782--793}
  (\bibinfo{year}{1934}).

\bibitem{johnston1963}
\bibinfo{author}{Johnston, H.~S.} \& \bibinfo{author}{Parr, C.}
\newblock \bibinfo{title}{{Activation energies from bond energies. I. Hydrogen
  transfer reactions}}.
\newblock \emph{\bibinfo{journal}{J. Am. Chem. Soc.}}
  \textbf{\bibinfo{volume}{85}}, \bibinfo{pages}{2544--2551}
  (\bibinfo{year}{1963}).

\bibitem{morse1929}
\bibinfo{author}{Morse, P.~M.}
\newblock \bibinfo{title}{{Diatomic molecules according to the wave mechanics.
  II. Vibrational levels}}.
\newblock \emph{\bibinfo{journal}{Phys. Rev.}} \textbf{\bibinfo{volume}{34}},
  \bibinfo{pages}{57--64} (\bibinfo{year}{1929}).

\bibitem{marcus1985}
\bibinfo{author}{Marcus, R.~A.} \& \bibinfo{author}{Sutin, N.}
\newblock \bibinfo{title}{{Electron transfers in chemistry and biology}}.
\newblock \emph{\bibinfo{journal}{Biochim. Biophys. Acta}}
  \textbf{\bibinfo{volume}{811}}, \bibinfo{pages}{265--322}
  (\bibinfo{year}{1985}).

\bibitem{slater1954}
\bibinfo{author}{Slater, J.~C.} \& \bibinfo{author}{Koster, G.~F.}
\newblock \bibinfo{title}{{Simplified LCAO method for the periodic potential
  problem}}.
\newblock \emph{\bibinfo{journal}{Phys. Rev.}} \textbf{\bibinfo{volume}{94}},
  \bibinfo{pages}{1498--1524} (\bibinfo{year}{1954}).

\bibitem{shi2004}
\bibinfo{author}{Shi, L.} \& \bibinfo{author}{Papaconstantopoulos, D.~A.}
\newblock \bibinfo{title}{{Modifications and extensions to Harrison's
  tight-binding theory}}.
\newblock \emph{\bibinfo{journal}{Phys. Rev. B}} \textbf{\bibinfo{volume}{70}},
  \bibinfo{pages}{205101} (\bibinfo{year}{2004}).

\bibitem{dronskowski1993}
\bibinfo{author}{Dronskowski, R.} \& \bibinfo{author}{Bl\"{o}chl, P.~E.}
\newblock \bibinfo{title}{{Crystal orbital Hamilton populations (COHP):
  energy-resolved visualization of chemical bonding in solids based on
  density-functional calculations}}.
\newblock \emph{\bibinfo{journal}{J. Phys. Chem.}}
  \textbf{\bibinfo{volume}{97}}, \bibinfo{pages}{8617--8624}
  (\bibinfo{year}{1993}).

\bibitem{marcus1993}
\bibinfo{author}{Marcus, R.~A.}
\newblock \bibinfo{title}{{Electron transfer reactions in chemistry. Theory and
  experiment}}.
\newblock \emph{\bibinfo{journal}{Rev. Mod. Phys.}}
  \textbf{\bibinfo{volume}{65}}, \bibinfo{pages}{599--610}
  (\bibinfo{year}{1993}).

\bibitem{eyring1935}
\bibinfo{author}{Eyring, H.}
\newblock \bibinfo{title}{{The activated complex in chemical reactions}}.
\newblock \emph{\bibinfo{journal}{J. Chem. Phys.}}
  \textbf{\bibinfo{volume}{3}}, \bibinfo{pages}{107--115}
  (\bibinfo{year}{1935}).

\bibitem{evans1935}
\bibinfo{author}{Evans, M.~G.} \& \bibinfo{author}{Polanyi, M.}
\newblock \bibinfo{title}{{Some applications of the transition state method to
  the calculation of reaction velocities, especially in solution}}.
\newblock \emph{\bibinfo{journal}{Trans. Faraday Soc.}}
  \textbf{\bibinfo{volume}{31}}, \bibinfo{pages}{875--894}
  (\bibinfo{year}{1935}).

\bibitem{vineyard1957}
\bibinfo{author}{Vineyard, G.~H.}
\newblock \bibinfo{title}{{Frequency factors and isotope effects in solid state
  rate processes}}.
\newblock \emph{\bibinfo{journal}{J. Phys. Chem. Solids}}
  \textbf{\bibinfo{volume}{3}}, \bibinfo{pages}{121--127}
  (\bibinfo{year}{1957}).

\bibitem{wilson1900}
\bibinfo{author}{Wilson, H.~A.}
\newblock \bibinfo{title}{{On the velocity of solidification and viscosity of
  super-cooled liquids}}.
\newblock \emph{\bibinfo{journal}{Philos. Mag.}} \textbf{\bibinfo{volume}{50}},
  \bibinfo{pages}{238--250} (\bibinfo{year}{1900}).

\bibitem{frenkel1932}
\bibinfo{author}{Frenkel, J.}
\newblock \bibinfo{title}{{Note on a relation between the speed of
  crystallization and viscosity}}.
\newblock \emph{\bibinfo{journal}{Phys. Z. Sowjetunion}}
  \textbf{\bibinfo{volume}{1}}, \bibinfo{pages}{498} (\bibinfo{year}{1932}).

\end{thebibliography}
\end{document}